\documentclass[aps,prd,reprint,superscriptaddress,amsmath,amssymb,longbibliography,nofootinbib,showkeys,floatfix]{revtex4-2}
\usepackage{graphicx}
\usepackage{booktabs}
\usepackage{microtype}
\usepackage{xcolor}
\definecolor{refblue}{RGB}{18,60,116}
\usepackage[colorlinks=true,allcolors=refblue]{hyperref}
\hypersetup{
  pdftitle={Comparative Temporal Analysis of Swift/XRT Afterglows in Seven Gamma-Ray Bursts: Single and Broken Power-Law Models},
  pdfauthor={Sachin Pandey, Kuldeep Kumar Sharma, Hum Chand},
  pdfkeywords={gamma-ray bursts, X-ray afterglows, Swift, X-Ray Telescope, broken power law, model selection}
}
\newcommand{\pairrange}[2]{{\footnotesize $[#1,\,#2]$}}

\makeatletter
\newenvironment{wideplot}{\par\noindent\begin{minipage}{\textwidth}\def\@captype{figure}\centering}{\end{minipage}\par}
\newenvironment{widetableblock}{\par\noindent\begin{minipage}{\textwidth}\def\@captype{table}\centering}{\end{minipage}\par}
\makeatother

\begin{document}

\title{Comparative Temporal Analysis of Swift/XRT Afterglows in Seven Gamma-Ray Bursts: Single and Broken Power-Law Models}
\author{Sachin Pandey}
\email{astrosachinphy@gmail.com}
\affiliation{Department of Physics \& Photonics Science, National Institute of Technology Hamirpur, Hamirpur, Himachal Pradesh, India}
\author{Kuldeep Kumar Sharma}
\affiliation{Department of Physics \& Photonics Science, National Institute of Technology Hamirpur, Hamirpur, Himachal Pradesh, India}
\author{Hum Chand}
\affiliation{Department of Physics \& Astronomical Science, Central University of Himachal Pradesh, Shahpur, Himachal Pradesh, India}

\begin{abstract}
We examined how gaps in coverage and short-lived peaks affect the decay slopes and break times inferred from seven gamma-ray burst (GRB) afterglows. We fitted single and continuous broken power laws to 5,637 flux measurements in the 0.3--10 keV band of the Swift X-Ray Telescope. Under an independent, asymmetric error model, one break lowered the corrected Akaike information criterion (AICc) relative to a single slope in six bursts. Two breaks gave the lowest AICc in five. GRBs 060729, 061121 and 090618 showed steep initial declines. In the first two bursts, masking early peaks had little effect on the initial slopes. Even with two breaks, the fits to both full light curves remained poor. The sum of squared standardized residuals per degree of freedom was 2.46 for GRB 060729 and 2.75 for GRB 061121. Resampling residuals in blocks widened the slope intervals. In GRB 221009A, removing one faint measurement changed the AICc advantage of two breaks over one from 82.89 to 82.41, but the breaks then reached their minimum allowed separation. Separate fits by readout mode performed comparably well. GRB 120711A lacked early coverage. A lower AICc alone cannot establish that a fitted segment represents a distinct emission phase.
\end{abstract}
\maketitle

\section{Introduction}\label{sec:introduction}

The X-ray flux of a gamma-ray burst (GRB) afterglow often follows a power law over part of its decline. In the external-shock model, the decay index depends on the shock dynamics and on which part of the synchrotron spectrum lies in the observing band \cite{Sari1998}. Over a longer interval the same afterglow may pass through several stages of decay.

The Neil Gehrels Swift Observatory has enabled rapid X-ray observations of GRBs \cite{Gehrels2004}. In some bursts, the X-Ray Telescope (XRT) records a steep decline in the first few minutes, a much shallower decay and a later steepening \cite{Nousek2006}. Flares can interrupt this sequence \cite{Zhang2006}. If a fit allows only one change in slope, it can merge the shallow and late segments into a single decay.

Even when the slopes on either side of a break are well measured, its timing can be uncertain. Swift/XRT observes a fading source at irregular intervals, and the width of each time bin depends on the count rate \cite{Evans2007,Evans2009}. If two fitted segments intersect in a gap, their slopes and normalizations determine the break time. How the flux changed during that gap remains unknown.

We fit power laws with zero, one and two breaks to seven Swift/XRT light curves. We examine the residuals of each fit and test how sensitive the slopes and break times are to individual measurements and to groups of adjacent points.

\section{Data and sample}\label{sec:data}

We selected seven well-sampled Swift/XRT afterglows with published redshift estimates (Table~\ref{tab:sample}). This choice favors bright, well-observed bursts. It allows us to compare individual light curves but gives no estimate of how common these breaks are in the GRB population. For GRB 120711A we adopt $z=1.405$. Tanvir et al.\ \cite{Tanvir2012} reported this value as a lower limit and tentatively identified it as the burst redshift.

On 5 December 2026 we downloaded the seven 0.3--10~keV \texttt{flux.qdp} files from the UK Swift Science Data Centre \cite{Evans2007,Evans2009}. Supplementary Material S1 lists the URLs and SHA-256 checksums. The final entry for GRB 060729 is an upper limit at $5{,}178{,}419$~s after the trigger. We excluded it, leaving 744 detections out of 745 entries for this burst and 5,637 detections in all. For each burst we fitted all three models to the same detections, including possible flares.

\begin{table*}[tp]
\centering
\caption{Adopted redshifts, numbers of detections ($N$) and rest-frame reference times ($t_0$) for the single power laws. We calculated $t_0$ as the geometric mean of the detection times, excluding the upper limit for GRB 060729.\label{tab:sample}}
\setlength{\tabcolsep}{6pt}
\renewcommand{\arraystretch}{1.12}
\begin{tabular*}{\textwidth}{@{\extracolsep{\fill}}lrrrl@{}}
\toprule
GRB & $z$ & $N$ & $t_0$ (s) & Redshift reference \\
\midrule
GRB 060729 & 0.54 & 744 & 12,057.576 & GCN 5373 \cite{Thoene2006} \\
GRB 061121 & 1.314 & 393 & 526.364 & GCN 5826 \cite{Bloom2006} \\
GRB 080411 & 1.03 & 336 & 16,542.785 & GCN 7587 \cite{Thoene2008} \\
GRB 090618 & 0.54 & 1,312 & 1,316.614 & GCN 9518 \cite{Cenko2009} \\
GRB 120711A & 1.405 & 218 & 11,605.571 & GCN 13441 \cite{Tanvir2012} \\
GRB 190114C & 0.4245 & 1,084 & 721.686 & GCN 23708 \cite{CastroTirado2019} \\
GRB 221009A & 0.151 & 1,550 & 92,266.732 & Malesani et al.\ \cite{Malesani2025} \\
\bottomrule
\end{tabular*}
\end{table*}
We converted the reported bin times, measured from the trigger, to rest-frame times using
\begin{equation}
 t_{\rm rest}=\frac{t_{\rm obs}}{1+z}.
 \label{eq:restframe}
\end{equation}
We retained the observed fluxes and the repository's count-to-flux conversion. This product uses a single conversion factor for each burst and therefore does not track spectral evolution \cite{SwiftDocs}. We did not reprocess the event lists.

\section{Methodology}\label{sec:methods}

\subsection{Temporal models}\label{subsec:temporal}

With $t$ in rest-frame seconds, a single power law describes the flux as

\begin{equation}
 F_X(t)=A t^{-\alpha}.
 \label{eq:singlepl}
\end{equation}
Allowing one change of slope at $t_b$ gives the continuous broken power law

\begin{equation}
 F_X(t)=A\begin{cases}
 (t/t_b)^{-\alpha_1}, & t\leq t_b,\\
 (t/t_b)^{-\alpha_2}, & t>t_b.
 \end{cases}
 \label{eq:brokenpl}
\end{equation}
In Eq.~\eqref{eq:singlepl}, $A$ is the flux at 1~s, often well outside the observed interval. We therefore fit the flux at $t_0=\exp(N^{-1}\sum_i\ln t_i)$. In the flux units of Table~\ref{tab:indices}, the single power law can be reconstructed from Tables~\ref{tab:sample} and~\ref{tab:indices} as $F_X(t)=10^f(t/t_0)^{-\alpha}$, where $f=\log_{10}F_X(t_0)$. In Eq.~\eqref{eq:brokenpl}, $A=F_X(t_b)$, so the same symbol $f$ denotes the logarithm of the flux at the break.

To allow for a shallow interval between two steeper declines \cite{Nousek2006,Zhang2006}, we extend Eq.~\eqref{eq:brokenpl} to a second break at $t_{b,2}>t_{b,1}=t_b$. Beyond it the flux is $F_X(t_{b,2})(t/t_{b,2})^{-\alpha_3}$. The three indices vary freely, so the fit need not follow this sequence. We stop at two breaks to apply the same comparison even to bursts with little early coverage.

\subsection{Fitting procedure and uncertainties}\label{subsec:fitting}

For a flux measurement $F_i$ and a model prediction $M(t_i)$, we define the residual $r_i=\ln[F_i/M(t_i)]$. We use the positive magnitudes of the quoted upper and lower errors, $\delta F_{+,i}$ and $\delta F_{-,i}$, to define two scales in log flux,
\[
 \begin{aligned}
 s_{+,i}&=\ln(1+\delta F_{+,i}/F_i),\\
 s_{-,i}&=-\ln(1-\delta F_{-,i}/F_i).
 \end{aligned}
\]
We take $s_i=s_{+,i}$ for $r_i\geq0$ and $s_i=s_{-,i}$ otherwise. With $u_i=r_i/s_i$, the two-piece Gaussian log likelihood for independent measurements is
\[
 \ell=\sum_i\left[\tfrac12\ln(2/\pi)
 -\ln(s_{+,i}+s_{-,i})-\tfrac12 u_i^2\right].
\]
This likelihood treats the bin times and quoted fractional errors as fixed.

We maximized $\ell$ with the bounded L-BFGS-B optimizer in SciPy 1.17.0 \cite{Virtanen2020} under Python 3.12.16. For each broken law, we tried break times at selected quantiles and at random locations in $\ln t$. At each start we estimated the slopes and normalization by linear least squares. We kept the converged solution with the highest likelihood. We allowed slopes from $-5$ to $10$. We restricted breaks to the 3rd through 97th percentiles of $\ln t$ and required $\ln(t_{b,2}/t_{b,1})\geq0.03$. The allowed log normalization extended ten natural-log units beyond each end of the observed log-flux range.

For each burst and model we simulated 499 light curves at the observed times. At each time we drew $|Z|$ for a standard normal variable $Z$. We added $s_{+,i}|Z|$ to the fitted log flux with probability $s_{+,i}/(s_{+,i}+s_{-,i})$ and subtracted $s_{-,i}|Z|$ otherwise. We refitted each curve from the original solution, trying two additional starts for broken laws. Table~\ref{tab:indices} gives the fitted parameters and the 16th and 84th percentiles of the refits. These ranges assume a fixed model and independent errors.

\subsection{Model comparison and goodness of fit}\label{subsec:model-comparison}

For $j=0,1,2$ breaks, the models have $k=2,4,6$ free parameters, respectively. We rank them within each burst using the corrected Akaike information criterion \cite{Akaike1974,Hurvich1989},
\[
 \mathrm{AICc}=-2\ell_{\max}+2k+\frac{2k(k+1)}{N-k-1}.
\]
For $j=0,1$ define
\begin{equation}
 \Delta_{j,j+1}=\mathrm{AICc}_{j}-\mathrm{AICc}_{j+1}.
 \label{eq:delta-aicc}
\end{equation}
A positive $\Delta_{j,j+1}$ favors the extra break. We report the model with the lowest of the three scores.

We assess fit quality in two ways. First, $D_j=\sum_i u_i^2/(N-k)$ measures scatter relative to the quoted errors. Values well above unity indicate excess scatter. We treat $D_j$ as descriptive because the errors are asymmetric and we estimate the break times from the data. Second, $\rho_j$ is the Pearson correlation between successive standardized residuals in time order. Adjacent points need not be equally spaced. If $b$ of the 499 simulated refits have $|\rho_{\rm sim}|\geq|\rho_{\rm obs}|$, we report $p_\rho=(b+1)/500$. This comparison tests residual ordering and gives no significance level for an extra break.

\section{Results}\label{sec:results}

\subsection{Observed and normalized light curves}\label{subsec:lightcurves}

\begin{figure}[tp]
\centering
\includegraphics[width=\columnwidth]{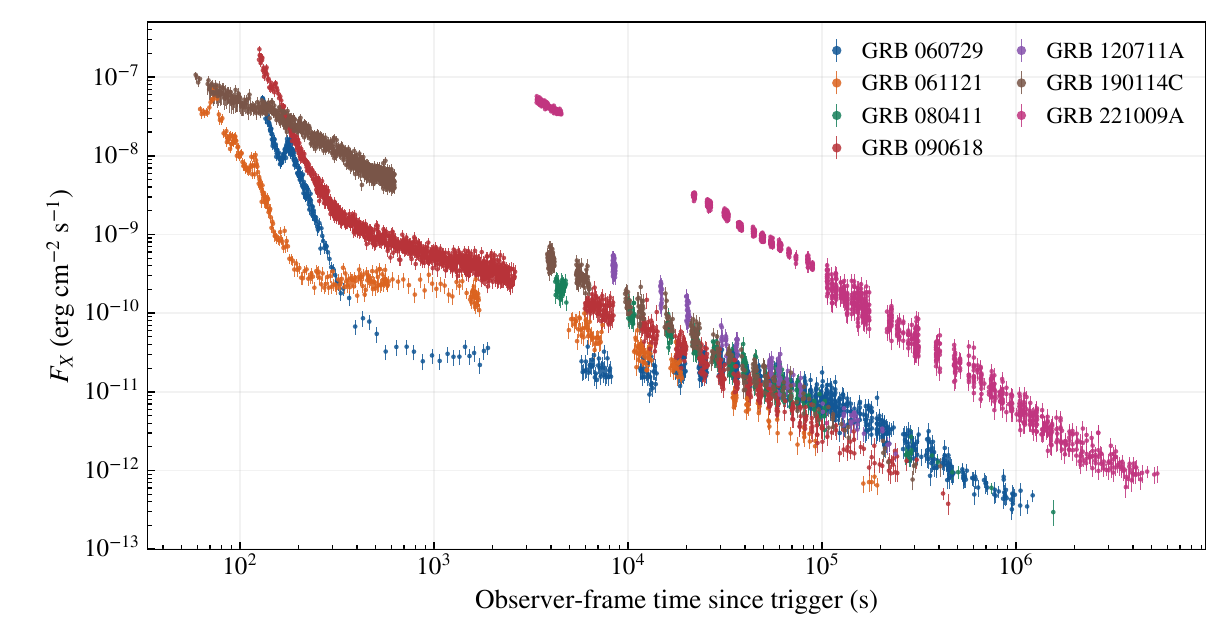}
\caption{Observed 0.3--10~keV Swift/XRT fluxes for all seven bursts, plotted against time since the trigger in the observer frame. Only detections are shown. We omit the final upper limit for GRB 060729. Differences in distance affect the observed fluxes.\label{fig:1}}
\end{figure}

Fig.~\ref{fig:1} shows the full light curves in the observer frame. In the rest frame, four bursts have a detection within 100~s of the trigger. For the other three the first detection comes after 2,000~s. The spacing of the measurements reflects both the observing schedule and the count-dependent binning \cite{Evans2007,Evans2009}.

\begin{figure}[tp]
\centering
\includegraphics[width=\columnwidth]{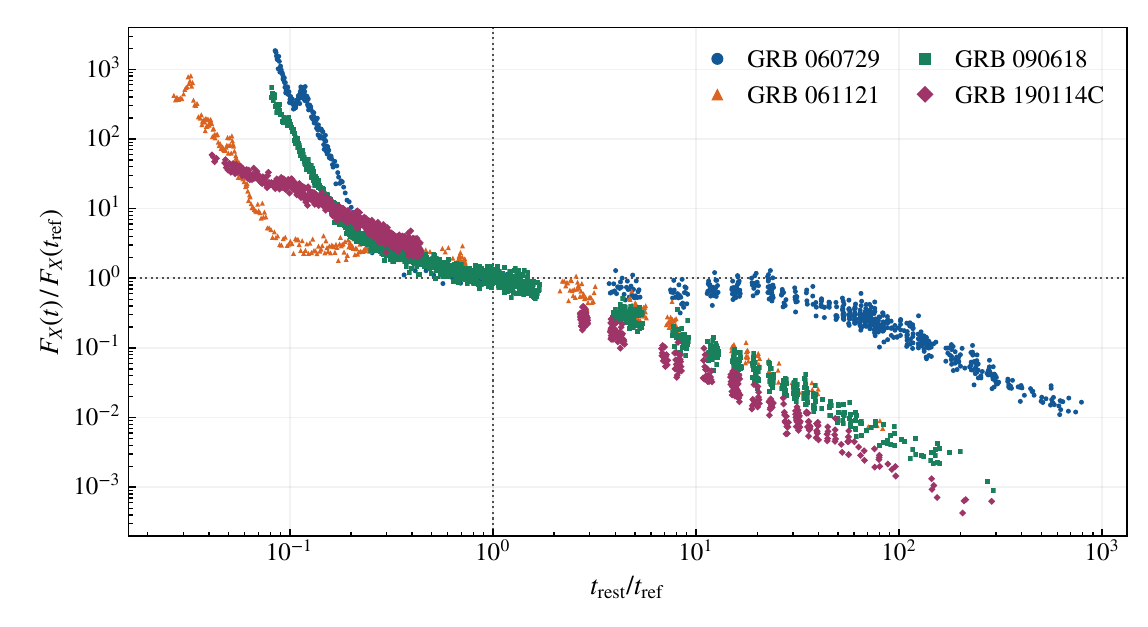}
\caption{Flux relative to the interpolated flux at 1,000~s in the rest frame. The dotted lines mark the reference time and unit flux ratio. Only four light curves bracket this time. For GRBs 061121 and 190114C the interpolation crosses a wide gap. This normalization affects only the display.\label{fig:2}}
\end{figure}

For Fig.~\ref{fig:2} we divided each flux by the flux at $t_{\rm ref}=1{,}000$~s in the rest frame. We estimated the reference flux by interpolating linearly in $\ln F_X$ versus $\ln t$ between the two measurements bracketing that time. GRBs 080411, 120711A and 221009A start at 2,074, 3,460 and 2,933~s, respectively. We omitted them from this figure to avoid extrapolating backward. All seven light curves enter the fits at their original flux scale.

\subsection{Single- and broken-power-law comparison}\label{subsec:fits}

Tables~\ref{tab:indices} and~\ref{tab:break-aicc} give the fitted parameters and model comparisons. Adding one break lowers AICc in six bursts. A second break lowers it further in five of those six (GRBs 060729, 061121, 090618, 190114C and 221009A). In GRB 080411 the first break lowers AICc by 32.14, whereas the second raises it by 1.56 and barely changes the residual scatter.

The initial slopes for GRBs 060729, 061121 and 090618 are 4.94, 4.45 and 5.24 in the one-break fits. In each case, adding a second break changes the initial slope by less than 0.10 and separates a shallow middle segment from a steeper final decline.

For GRB 120711A, a single power law gives the lowest AICc, with $\alpha=1.589$ and a conditional range of $[1.577,1.603]$. The one- and two-break scores are only 1.99 and 0.83 units higher. In the one-break fit, the central 68\% of the simulated initial slopes span $-0.48$ to $1.57$. The light curve begins too late to tell whether an earlier decline was steep.

The steepest slope fitted to GRB 120711A belongs to the middle segment of the two-break model. This segment covers just 8,291--8,597~s (23 of 218 detections). Its logarithmic width of 0.0362 is close to the minimum of 0.03. We obtain $\alpha_2=6.978$, with a 16th--84th percentile range of 1.710--8.460. We find no credible evidence for a distinct decay phase in this interval.

\subsection{Event-level fit diagnostics}\label{subsec:diagnostics}

Figs.~\ref{fig:3}--\ref{fig:9} show the fits and their standardized residuals. The largest departures from a one-break law occur in GRBs 060729, 061121 and 090618 (Figs.~\ref{fig:3}, \ref{fig:4} and~\ref{fig:6}). Adding a second break reduces $D$ from 5.60 to 2.46, from 4.74 to 2.75 and from 2.23 to 1.28, respectively. Even with two breaks, the fits to GRBs 060729 and 061121 remain poor. The corresponding correlations fall from 0.808 to 0.585, from 0.788 to 0.635 and from 0.541 to 0.235. For each burst, the observed $|\rho_2|$ exceeds all 499 simulated values ($p_\rho=0.002$).

For GRB 190114C, the scatter alone gives little indication of a problem. The two-break fit has $D_2=1.00$, yet adjacent residuals remain correlated ($\rho_2=0.104$, $p_\rho=0.002$). For GRBs 080411 and 120711A, the observed correlations fall within the range expected from the simulations for all three models.

\begin{table*}[p]
\centering
\caption{Fits to the Swift/XRT detections. The number of breaks is $j$. Each estimate is followed by the 16th and 84th percentiles of 499 independent-error refits. The quantity $f$ is the base-10 logarithm of the flux in $\mathrm{erg\,cm^{-2}\,s^{-1}}$ at $t_0$ (Table~\ref{tab:sample}) for $j=0$ and at the first break otherwise. For $j=0$, $\alpha_1$ is the single slope. Times are in rest-frame seconds. Sec.~\ref{sec:rob} examines the effect of residual correlations.\label{tab:indices}}
\small\renewcommand{\arraystretch}{1.08}
\setlength{\tabcolsep}{2pt}
\begin{tabular*}{\textwidth}{@{\extracolsep{\fill}}lccccccc@{}}
\toprule
GRB & $j$ & $f$ & $t_{b,1}$ (s) & $t_{b,2}$ (s) & $\alpha_1$ & $\alpha_2$ & $\alpha_3$\\
\midrule
060729 & 0 & $-10.377$ & -- & -- & $1.122$ & -- & --\\
 &  & \pairrange{-10.380}{-10.374} &  &  & \pairrange{1.120}{1.125} &  & \\
 & 1 & $-9.607$ & $240.9$ & -- & $4.944$ & $0.652$ & --\\
 &  & \pairrange{-9.623}{-9.589} & \pairrange{237.9}{244.0} &  & \pairrange{4.892}{4.997} & \pairrange{0.647}{0.659} & \\
 & 2 & $-10.513$ & $364.0$ & $35{,}627$ & $4.982$ & $0.115$ & $1.258$\\
 &  & \pairrange{-10.540}{-10.490} & \pairrange{358.3}{370.0} & \pairrange{34{,}602}{36{,}679} & \pairrange{4.939}{5.029} & \pairrange{0.098}{0.131} & \pairrange{1.241}{1.273}\\
\midrule
061121 & 0 & $-9.478$ & -- & -- & $1.214$ & -- & --\\
 &  & \pairrange{-9.482}{-9.474} &  &  & \pairrange{1.210}{1.218} &  & \\
 & 1 & $-9.256$ & $84.0$ & -- & $4.450$ & $0.740$ & --\\
 &  & \pairrange{-9.268}{-9.245} & \pairrange{83.2}{84.8} &  & \pairrange{4.405}{4.486} & \pairrange{0.734}{0.747} & \\
 & 2 & $-9.498$ & $94.3$ & $1{,}421$ & $4.494$ & $0.279$ & $1.213$\\
 &  & \pairrange{-9.512}{-9.482} & \pairrange{93.3}{95.4} & \pairrange{1{,}325}{1{,}531} & \pairrange{4.455}{4.533} & \pairrange{0.253}{0.309} & \pairrange{1.195}{1.233}\\
\midrule
080411 & 0 & $-10.611$ & -- & -- & $1.177$ & -- & --\\
 &  & \pairrange{-10.616}{-10.606} &  &  & \pairrange{1.165}{1.188} &  & \\
 & 1 & $-9.716$ & $3{,}210$ & -- & $0.355$ & $1.238$ & --\\
 &  & \pairrange{-10.021}{-9.615} & \pairrange{2{,}626}{5{,}723} &  & \pairrange{-0.604}{0.891} & \pairrange{1.223}{1.256} & \\
 & 2 & $-10.027$ & $5{,}868$ & $133{,}013$ & $0.871$ & $1.264$ & $1.048$\\
 &  & \pairrange{-10.163}{-9.958} & \pairrange{5{,}105}{7{,}800} & \pairrange{20{,}540}{138{,}716} & \pairrange{0.787}{0.955} & \pairrange{1.249}{1.335} & \pairrange{0.950}{1.219}\\
\midrule
090618 & 0 & $-9.406$ & -- & -- & $1.287$ & -- & --\\
 &  & \pairrange{-9.408}{-9.404} &  &  & \pairrange{1.285}{1.290} &  & \\
 & 1 & $-8.688$ & $189.0$ & -- & $5.238$ & $0.997$ & --\\
 &  & \pairrange{-8.693}{-8.684} & \pairrange{188.3}{189.8} &  & \pairrange{5.198}{5.270} & \pairrange{0.994}{1.001} & \\
 & 2 & $-8.822$ & $202.7$ & $5{,}712$ & $5.140$ & $0.794$ & $1.377$\\
 &  & \pairrange{-8.827}{-8.816} & \pairrange{201.8}{203.6} & \pairrange{5{,}410}{6{,}000} & \pairrange{5.104}{5.171} & \pairrange{0.787}{0.802} & \pairrange{1.360}{1.391}\\
\midrule
120711A & 0 & $-10.207$ & -- & -- & $1.589$ & -- & --\\
 &  & \pairrange{-10.213}{-10.200} &  &  & \pairrange{1.577}{1.603} &  & \\
 & 1 & $-9.743$ & $6{,}099$ & -- & $1.484$ & $1.619$ & --\\
 &  & \pairrange{-10.676}{-9.382} & \pairrange{3{,}592}{22{,}627} &  & \pairrange{-0.483}{1.572} & \pairrange{1.596}{1.678} & \\
 & 2 & $-9.908$ & $8{,}291$ & $8{,}597$ & $1.395$ & $6.978$ & $1.562$\\
 &  & \pairrange{-9.933}{-9.692} & \pairrange{6{,}104}{8{,}371} & \pairrange{8{,}533}{22{,}451} & \pairrange{1.201}{1.455} & \pairrange{1.710}{8.460} & \pairrange{1.502}{1.595}\\
\midrule
190114C & 0 & $-8.590$ & -- & -- & $1.308$ & -- & --\\
 &  & \pairrange{-8.593}{-8.588} &  &  & \pairrange{1.305}{1.311} &  & \\
 & 1 & $-8.137$ & $312.8$ & -- & $1.413$ & $1.286$ & --\\
 &  & \pairrange{-8.218}{-8.064} & \pairrange{275.2}{359.4} &  & \pairrange{1.401}{1.429} & \pairrange{1.281}{1.290} & \\
 & 2 & $-8.176$ & $330.8$ & $10{,}930$ & $1.423$ & $1.240$ & $1.481$\\
 &  & \pairrange{-8.222}{-8.132} & \pairrange{306.5}{356.9} & \pairrange{9{,}228}{12{,}977} & \pairrange{1.413}{1.437} & \pairrange{1.231}{1.248} & \pairrange{1.458}{1.513}\\
\midrule
221009A & 0 & $-9.560$ & -- & -- & $1.528$ & -- & --\\
 &  & \pairrange{-9.562}{-9.559} &  &  & \pairrange{1.527}{1.530} &  & \\
 & 1 & $-9.255$ & $59{,}873$ & -- & $1.506$ & $1.620$ & --\\
 &  & \pairrange{-9.314}{-9.195} & \pairrange{54{,}661}{65{,}439} &  & \pairrange{1.504}{1.508} & \pairrange{1.614}{1.625} & \\
 & 2 & $-9.478$ & $84{,}471$ & $97{,}613$ & $1.504$ & $2.694$ & $1.566$\\
 &  & \pairrange{-9.507}{-9.408} & \pairrange{75{,}862}{88{,}369} & \pairrange{93{,}029}{108{,}468} & \pairrange{1.502}{1.506} & \pairrange{2.031}{2.927} & \pairrange{1.556}{1.573}\\
\bottomrule
\end{tabular*}
\end{table*}
\clearpage

\onecolumngrid
\begin{wideplot}
\centering
\includegraphics[width=0.86\textwidth]{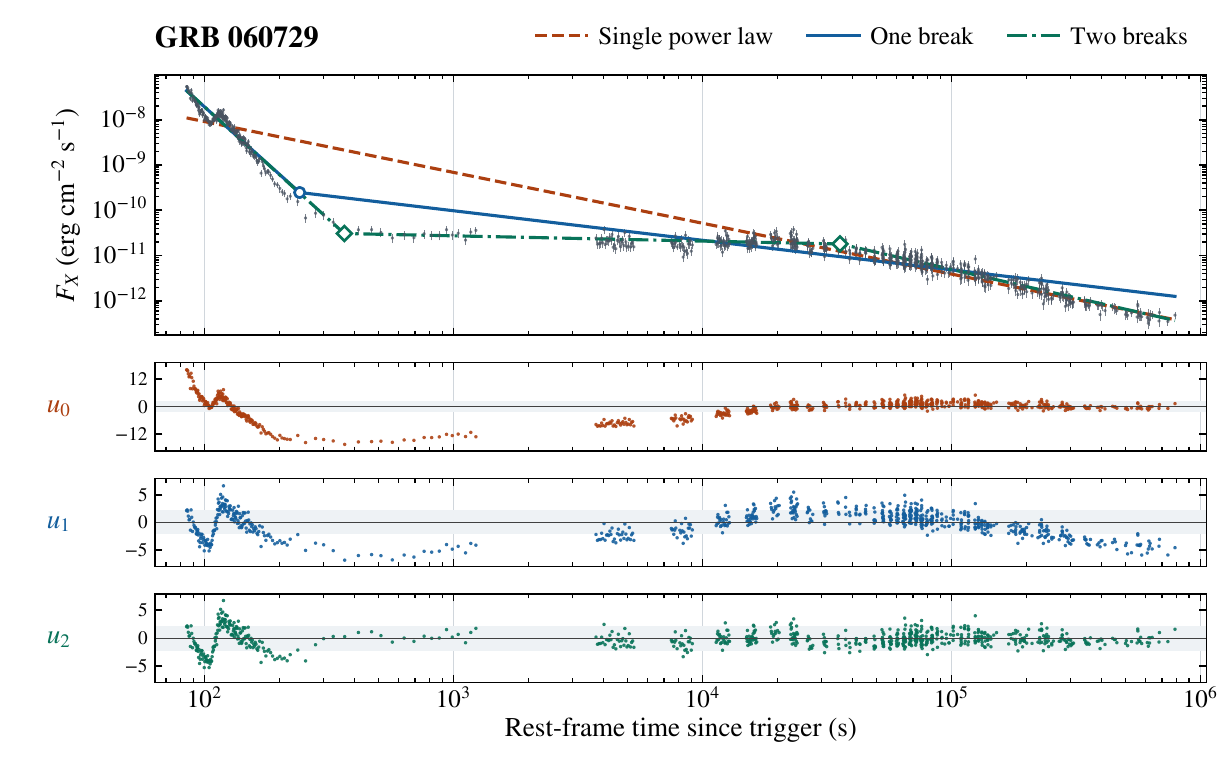}
\caption{GRB 060729. The upper panel shows the 0.3--10~keV fluxes, their quoted errors and the three fitted curves. The circle marks the break in the one-break fit. Diamonds mark the two breaks in the three-segment fit. The lower panels show standardized residuals $u_j$ for $j=0,1,2$ breaks. Shading spans $-2$ to $+2$. Figs.~\ref{fig:4}--\ref{fig:9} use the same symbols and shading.\label{fig:3}}
\end{wideplot}

\vfill
\begin{wideplot}
\centering
\includegraphics[width=0.86\textwidth]{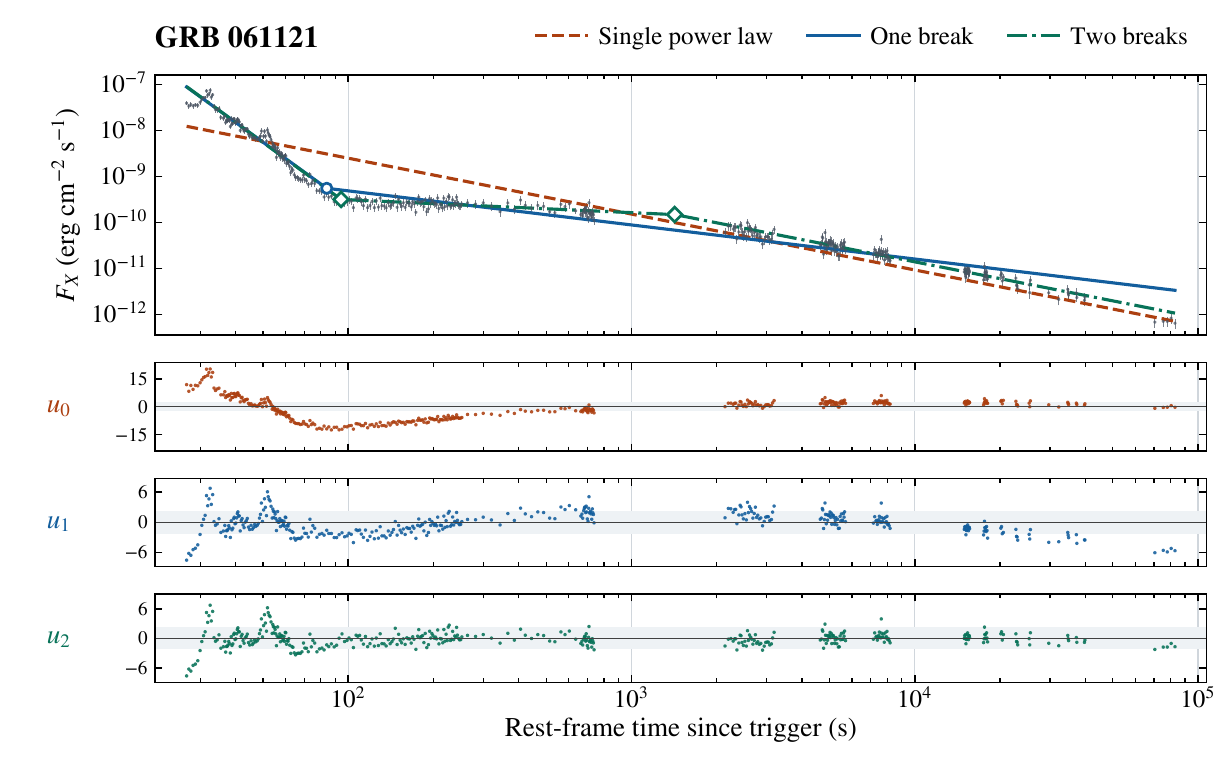}
\caption{GRB 061121. The second break at 1,421~s falls between measurements at 738 and 2,139~s. The adjacent residual correlation remains high ($\rho_2=0.635$).\label{fig:4}}
\end{wideplot}

\newpage
\begin{wideplot}
\centering
\includegraphics[width=0.86\textwidth]{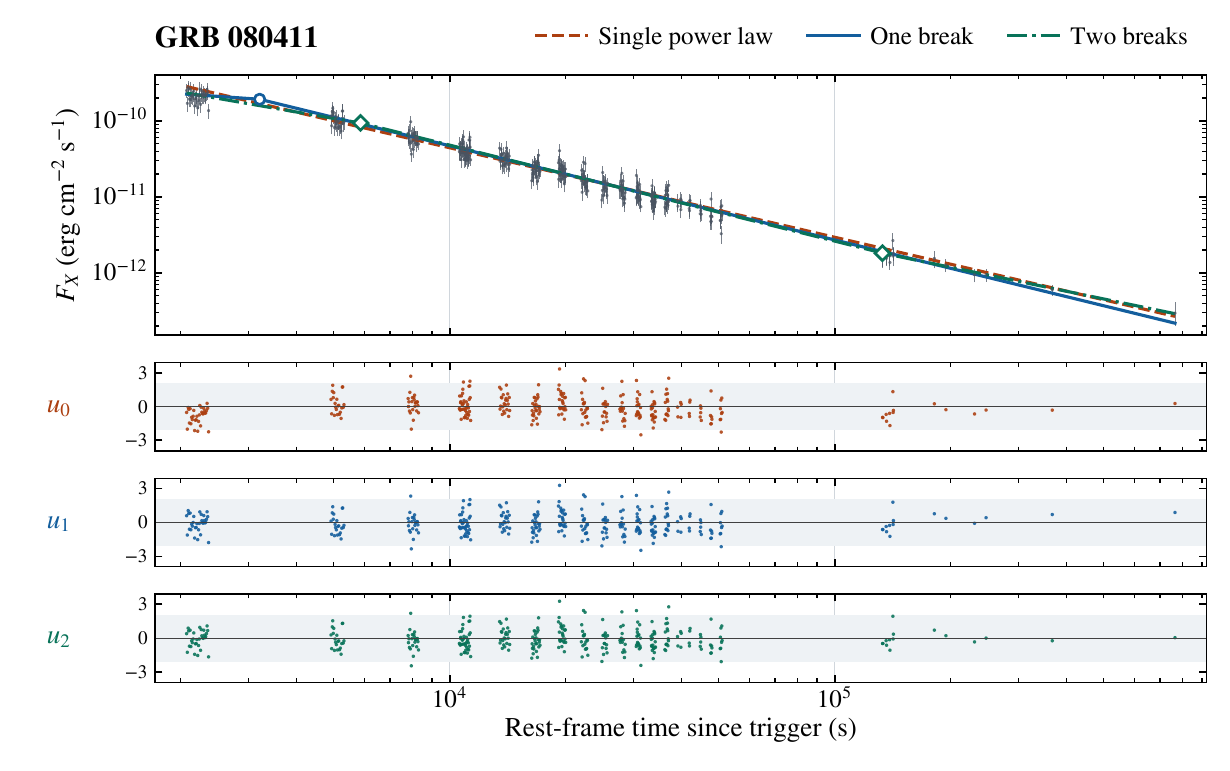}
\caption{GRB 080411. The first break reduces the scatter. Adding a second break changes $D$ by less than 0.01.\label{fig:5}}
\end{wideplot}

\vfill
\begin{wideplot}
\centering
\includegraphics[width=0.86\textwidth]{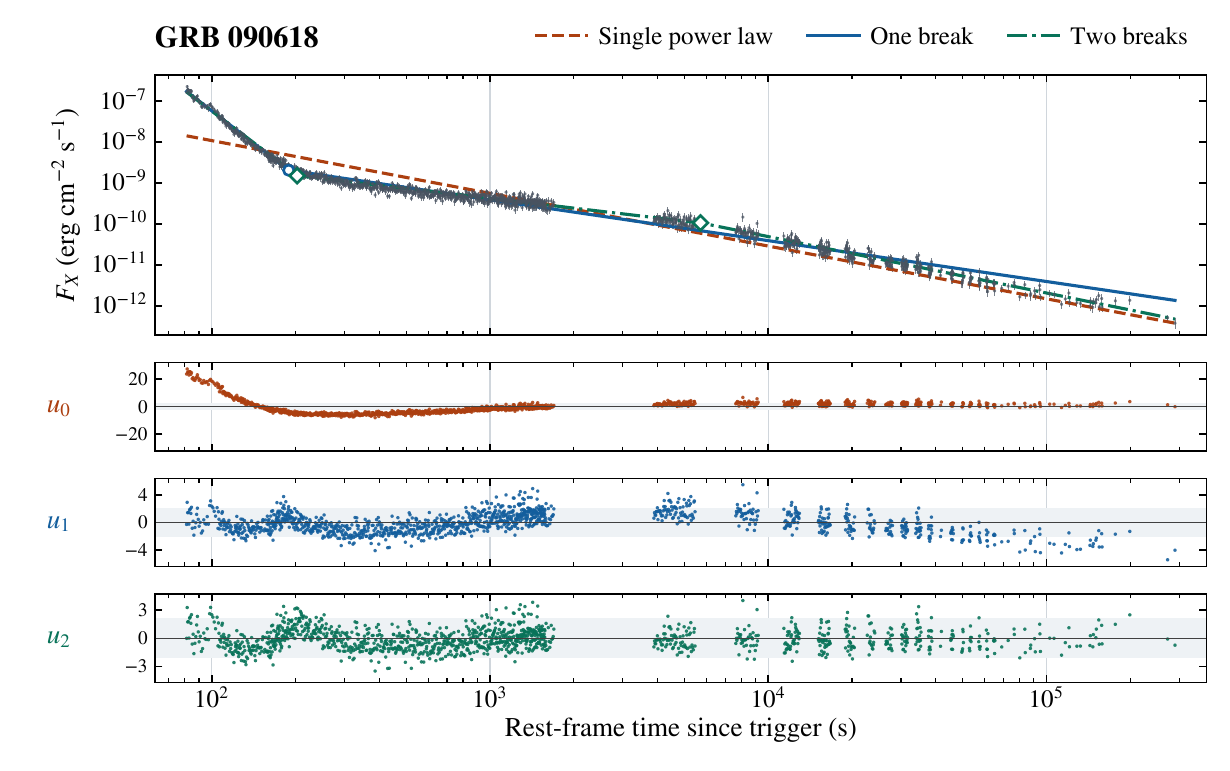}
\caption{GRB 090618. The second break reduces $D$ from 2.23 to 1.28. Runs of positive and negative residuals remain visible.\label{fig:6}}
\end{wideplot}

\newpage
\begin{wideplot}
\centering
\includegraphics[width=0.86\textwidth]{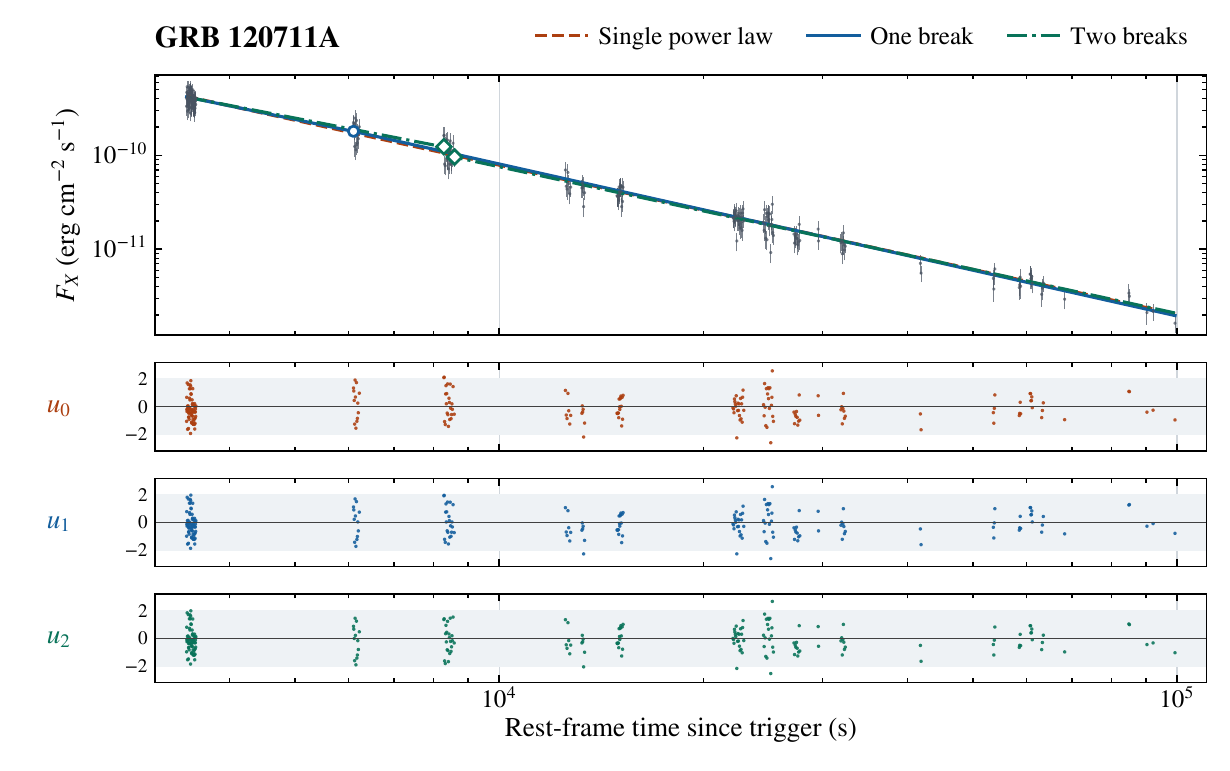}
\caption{GRB 120711A. The first detection is at 3,460~s in the rest frame. The three fits nearly coincide over most of the observed interval.\label{fig:7}}
\end{wideplot}

\vfill
\begin{wideplot}
\centering
\includegraphics[width=0.86\textwidth]{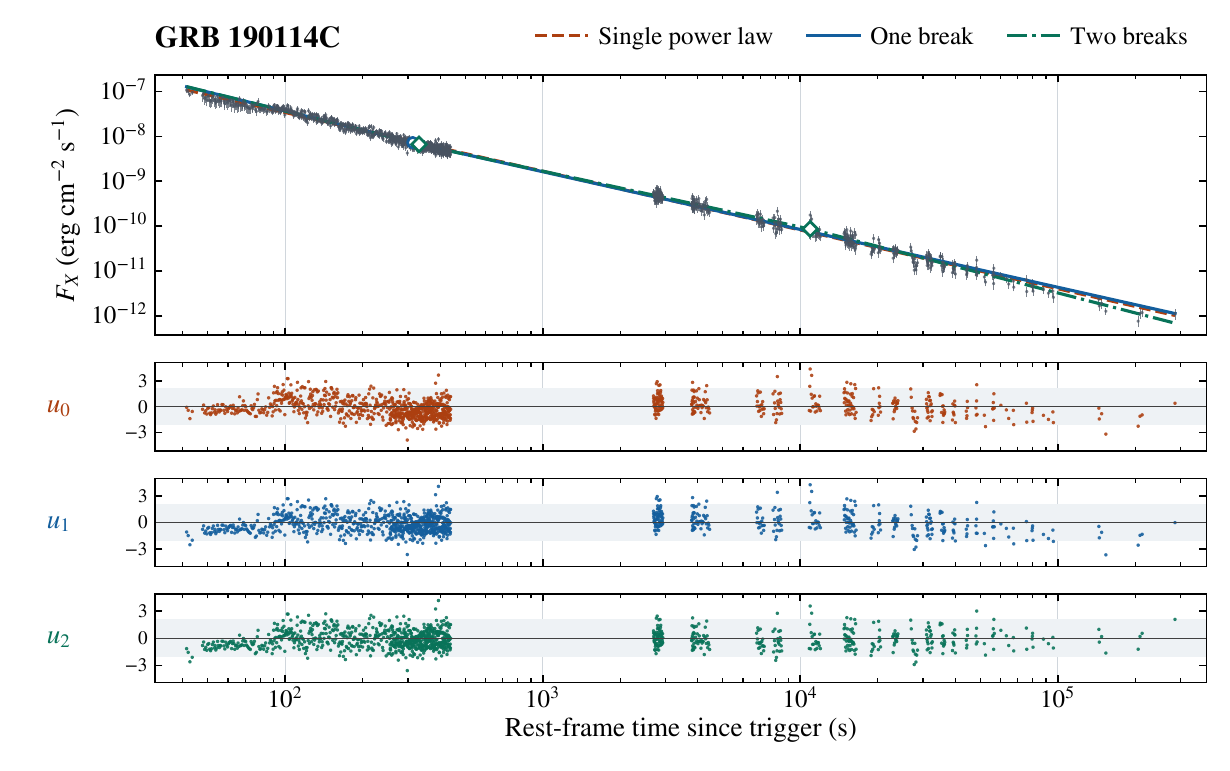}
\caption{GRB 190114C. Despite a scatter of $D_2=1.00$, consecutive residuals in the two-break fit remain positively correlated.\label{fig:8}}
\end{wideplot}
\newpage

\begin{wideplot}
\centering
\includegraphics[width=0.86\textwidth]{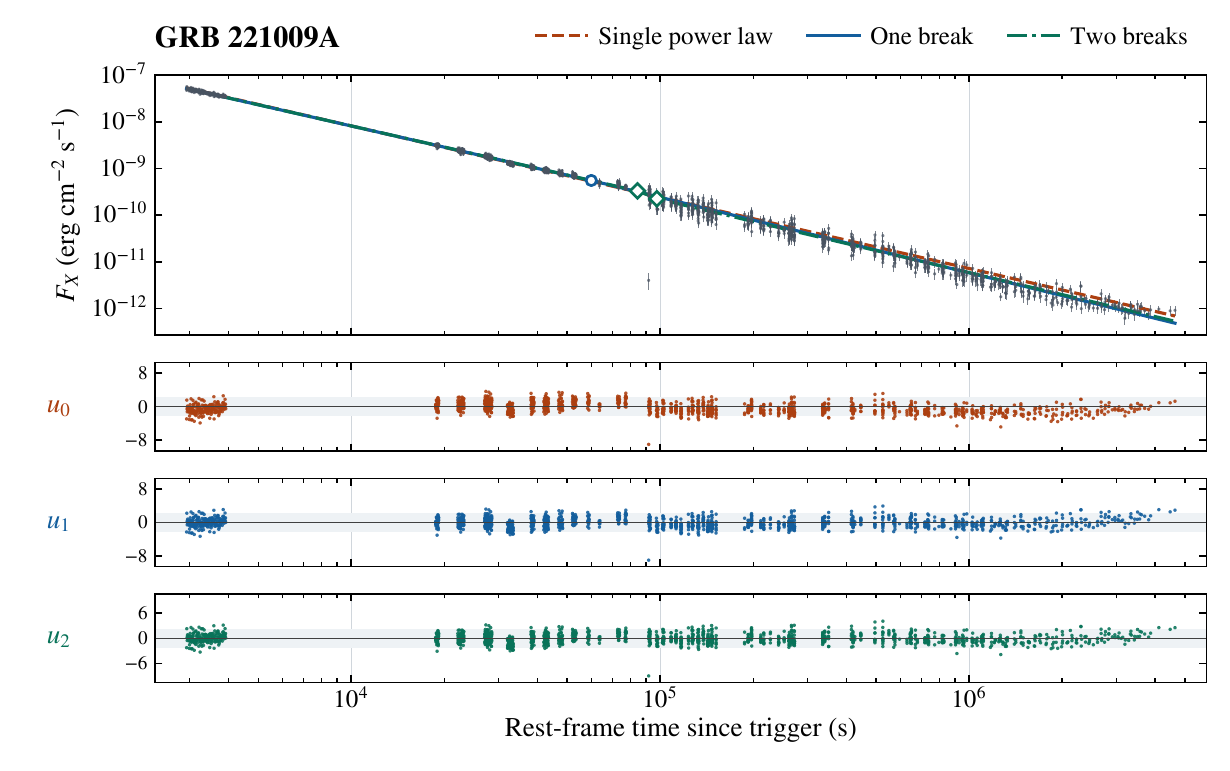}
\caption{GRB 221009A. The faint point at 91,818~s is the first photon-counting bin. The first break falls between the reported times of the last windowed-timing bin and the first photon-counting bin. Table~\ref{tab:break-aicc} compares fits with and without the faint point.\label{fig:9}}
\end{wideplot}
\medskip

\begin{widetableblock}
\centering
\caption{Model comparisons and residual diagnostics. A positive $\Delta_{01}$ or $\Delta_{12}$ favors an additional break. The subscripts of $D$ (scatter) and $\rho$ (adjacent correlation) count breaks, and $j_{\min}$ gives the number at minimum AICc. An asterisk ($\ast$) marks zero exceedances in 499 refits ($p_\rho=0.002$). For zero, one and two breaks, $p_\rho$ is 0.484, 0.142 and 0.148 for GRB 080411 and 0.760, 0.846 and 0.918 for GRB 120711A. The last row omits the first photon-counting bin of GRB 221009A. We did not repeat the correlation simulations for that row.\label{tab:break-aicc}}
\small\renewcommand{\arraystretch}{1.1}
\setlength{\tabcolsep}{3pt}
\begin{tabular*}{\textwidth}{@{\extracolsep{\fill}}lrrrrrrrrc@{}}
\toprule
GRB & $\Delta_{01}$ & $\Delta_{12}$ & $D_0$ & $D_1$ & $D_2$ & $\rho_0$ & $\rho_1$ & $\rho_2$ & $j_{\min}$\\
\midrule
060729 & $10{,}693.32$ & $2{,}326.60$ & 20.00 & 5.60 & 2.46 & $0.940^{\ast}$ & $0.808^{\ast}$ & $0.585^{\ast}$ & 2\\
061121 & $12{,}338.95$ & $779.26$ & 36.29 & 4.74 & 2.75 & $0.969^{\ast}$ & $0.788^{\ast}$ & $0.635^{\ast}$ & 2\\
080411 & $32.14$ & $-1.56$ & 0.94 & 0.83 & 0.83 & $0.036$ & $-0.079$ & $-0.088$ & 1\\
090618 & $28{,}863.92$ & $1{,}239.70$ & 24.26 & 2.23 & 1.28 & $0.959^{\ast}$ & $0.541^{\ast}$ & $0.235^{\ast}$ & 2\\
120711A & $-1.99$ & $1.16$ & 0.89 & 0.89 & 0.87 & $0.021$ & $0.012$ & $-0.008$ & 0\\
190114C & $89.83$ & $96.92$ & 1.17 & 1.09 & 1.00 & $0.246^{\ast}$ & $0.178^{\ast}$ & $0.104^{\ast}$ & 2\\
221009A & $540.39$ & $82.89$ & 1.69 & 1.34 & 1.28 & $0.323^{\ast}$ & $0.164^{\ast}$ & $0.128^{\ast}$ & 2\\
\midrule
221009A (1,549 bins) & $540.51$ & $82.41$ & 1.64 & 1.29 & 1.23 & $0.341$ & $0.178$ & $0.137$ & 2\\
\bottomrule
\end{tabular*}
\end{widetableblock}
\medskip\twocolumngrid
\subsection{The readout-mode change in GRB 221009A}\label{sec:pc}

The largest negative residual in GRB 221009A ($u_2=-8.94$) comes from the first photon-counting (PC) bin, at 91,818~s in the rest frame or 105,682~s after the trigger. The detailed XRT record \cite{PCdetail} lists 56 aperture counts and an estimated 36.89 background counts in 3,239~s of exposure spread over 16,276~s. The next bin has 20.71 net counts in just 55~s of exposure, compared with 19.11 net counts in the first. The corrected rates are 0.064 and 4.01 counts per second, corresponding to fluxes of $4.01\times10^{-12}$ and $2.53\times10^{-10}~\mathrm{erg\,cm^{-2}\,s^{-1}}$. The binned data cannot distinguish intrinsic variability from an exposure or extraction problem.

We kept the first PC bin in the main analysis and repeated all three fits without it. For each sample we also searched over break times, optimizing the slopes and normalization at each trial. We refined local minima on a grid and, for two breaks, added three differential evolution runs and a scan along the minimum separation boundary.

Omitting the bin changes $\Delta_{12}$ from 82.89 to 82.41 and $D_2$ from 1.28 to 1.23 (Table~\ref{tab:break-aicc}). The break times move from 84,471 and 97,613~s to 91,371 and 94,154~s. The latter pair reaches the lower bound on log separation, 0.03, and $\alpha_2$ rises from 2.69 to 7.18. A solution at 89,610 and 97,613~s gives $\alpha_2=3.52$ at a cost of only 0.35 AICc units. The preference for two breaks survives the deletion, but the middle slope is poorly constrained.

In both fits the first break falls between the last windowed-timing (WT) measurement at 77,693~s and the time assigned to the first retained PC bin. We therefore fitted a separate power law in each mode, allowing a discontinuity. We summed the two log likelihoods and applied one penalty for four parameters. Relative to the continuous two-break fit, this model scores 2.32 AICc units lower with all bins and 1.31 units higher after deletion. Without simultaneous measurements in both modes, we cannot distinguish a mode offset from a short physical transition.

\subsection{Sensitivity to early peaks and correlated residuals}\label{sec:rob}

\textit{Early peaks.}
We chose intervals around peaks in the two-break residuals and refitted all three models. Masking 110--135~s removed 62 detections from GRB 060729. Masking 30--36 and 48--57~s removed 40 from GRB 061121. We used the reported rest-frame times and made no assumption about the origin of the peaks.

\begin{table}[tb]
\centering
\caption{Two-break fits before and after masking early peaks. Times are in rest-frame seconds. The full samples give the primary results.\label{tab:mask}}
\footnotesize\renewcommand{\arraystretch}{1.15}
\setlength{\tabcolsep}{2pt}
\begin{tabular*}{\columnwidth}{@{\extracolsep{\fill}}llrrrr@{}}
\toprule
GRB & Sample & $\alpha_1$ & $t_{b,1}$ & $t_{b,2}$ & $D_2$\\
\midrule
060729 & Full & 4.982 & 364.0 & 35,627 & 2.46\\
       & Masked & 5.028 & 346.5 & 35,627 & 1.70\\
061121 & Full & 4.494 & 94.3 & 1,421 & 2.75\\
       & Masked & 4.344 & 93.0 & 1,421 & 1.64\\
\bottomrule
\end{tabular*}
\end{table}

Both declines remain steep (Table~\ref{tab:mask}). The first breaks move earlier by 17.6 and 1.3~s, respectively. The second breaks do not change at the precision shown. The scatter decreases, but adjacent correlations remain positive (0.39 and 0.47). Wider masks give $\alpha_1=5.11$ for GRB 060729 (105--140~s) and 4.40 for GRB 061121 (29--37 and 47--58~s). Supplementary Material S1 includes the one-break fits and separate deletions of the two peaks in GRB 061121.

\textit{Residual dependence.}
We adapted the blockwise wild bootstrap \cite{Shao2010,Shao2011}. In each replicate we grouped the ordered log residuals into blocks of 20, shifting the boundaries by a random offset of 0--19 bins. Each block received an independent random sign ($+1$ or $-1$ with equal probability), preserving products of residuals within the block. We added the signed residuals to the fitted log fluxes and refitted at the original epochs. We ran 499 replicates per model and also tested 10- and 40-bin blocks for two breaks.

With 20-bin blocks, the central 68\% range of $\alpha_1$ in the two-break fit widens from 4.94--5.03 to 4.59--5.39 for GRB 060729 and from 4.46--4.53 to 4.19--4.86 for GRB 061121. Blocks of 10 and 40 bins also give wider ranges than the independent simulations. In GRB 221009A the range for the second break expands from 93,029--108,468~s to 94,391--425,009~s with 20-bin blocks.

\section{Discussion}\label{sec:discussion}

In GRB 061121 the single post-break slope of 0.74 combines two distinct trends. Allowing a second break gives indices of 0.28 and 1.21. The fitted segments intersect at 1,421~s, between observations at 738 and 2,139~s. The assumed continuity of the curve places the break in this gap. The data do not show how rapidly the slope changed.

We exclude GRB 120711A from the steep early-decay group. Its observations begin well after the first breaks in GRBs 060729, 061121 and 090618.

The early declines in these three bursts could be the fading tail of the prompt emission \cite{Nousek2006,Zhang2006}. The slope depends on the time origin and on the underlying afterglow. A test of high-latitude emission would need spectral indices and a model separating the two components \cite{Zhang2006}.

Neither the teraelectronvolt detection of GRB 190114C \cite{MAGIC2019} nor the exceptional luminosity of GRB 221009A \cite{Malesani2025} gives a unique physical interpretation to the breaks we measure in the XRT band.

In GRB 221009A, just 31 of 1,550 measurements fall between the fitted breaks. A run of residuals of the same sign contributes repeatedly to the independent-error likelihood. An extra segment can therefore lower AICc even when its duration is uncertain.

\section{Limitations and reproducibility}\label{sec:limitations}

Table~\ref{tab:indices} assumes independent errors at fixed bin times. The bootstrap preserves local structure, but blocks of equal size span different durations and can cross gaps. Random signs impose symmetry. These ranges measure sensitivity to dependence. They do not guarantee confidence coverage or correct the AICc ranking.

A clean run of S1 reproduced Tables~\ref{tab:indices}--\ref{tab:mask} and Figs.~\ref{fig:1}--\ref{fig:9}. We used Matplotlib 3.10.8 to plot the archived data and fitted curves.

\section{Conclusions}\label{sec:conclusions}

GRBs 060729, 061121 and 090618 show steep initial declines followed by shallow segments. In the first two, masking peaks leaves the declines steep, yet the full two-break fits remain poor. GRB 120711A lacks comparable early coverage.

With independent errors, one break lowers AICc in six bursts and two breaks minimize it in five. For GRB 221009A this ranking survives removal of the first PC bin, but the breaks then reach their minimum separation. The duration and origin of the intervening segment remain uncertain.

\makeatletter
\newcommand{\disclosureheading}{%
  \@startsection{section}{1}{\z@}{10pt plus 2pt minus 1pt}{5pt}%
    {\normalfont\small\bfseries\centering}*}
\makeatother
\disclosureheading{Data availability}
This work made use of data supplied by the UK Swift Science Data Centre at the University of Leicester. The input light curves are available at \url{https://www.swift.ac.uk/xrt_curves/}. Supplementary Material S1, supplied with this preprint as ancillary files, contains the seven QDP files, source URLs, SHA-256 checksums, software versions, fitting and plotting scripts, and unrounded results for Tables~\ref{tab:indices}--\ref{tab:mask}. It also includes selected fields from the two PC records used for the count-rate check and the results of the block bootstrap, deletion tests and break-time searches.

\disclosureheading{Use of generative AI}

The authors used ChatGPT (OpenAI) to check grammar, improve
language clarity, and assist with code
verification. The authors reviewed the output and take full
responsibility for the manuscript.

\disclosureheading{Funding}
The authors received no specific grant for this study from any public, commercial, or nonprofit funding agency.

\disclosureheading{Competing interests}
The authors declare no known financial interests or personal relationships that could reasonably be perceived as influencing this work.

\disclosureheading{CRediT authorship contribution statement}
\textbf{Sachin Pandey:} Conceptualization, Methodology, Formal analysis, Investigation, Visualization, and Writing -- original draft.\par\smallskip
\noindent\textbf{Kuldeep Kumar Sharma:} Supervision, Methodology, and Writing -- review and editing.\par\smallskip
\noindent\textbf{Hum Chand:} Supervision, Conceptualization, and Writing -- review and editing.

\bibliography{references}
\end{document}